# Triple-junction dynamics and cross-interface grain growth in Cu–Cu direct bonding

**Serhii Abakumov**[2], **Chih Chen**[3], **Andriy Gusak**[1,2]

[1] Ensemble3 Centre of Excellence, Warsaw, Poland
[2] Bohdan Khmelnytsky National University of Cherkasy, Ukraine
[3] National Yang Ming Chiao Tung University, Hsinchu, Taiwan

## Abstract

We develop two-dimensional curvature-driven models of cross-interface grain growth after Cu–Cu direct bonding. An initially flat bonding interface develops curvature as unbalanced triple junctions move. In the boundary-controlled limit, an isolated junction and a pair of oppositely oriented junctions admit self-similar solutions with displacements proportional to the square root of time. For a periodic one-sided array, the model gives an inverse-spacing dependence of the propagation speed. A statistical approximation applied to random arrays recovers a Hillert-type dependence for the signed mean velocity and distinguishes this velocity from the rate of mutual penetration across the original bonding plane. We also formulate a phenomenological pinning model to motivate tests of the role of residual voids.

## 1. Introduction

### Experimental motivation

Chang, Song, and Chen [1] studied cross-interface grain growth during the final stages of Cu–Cu direct bonding. This phenomenon may influence the mechanical properties of Cu/Cu bonds. Cross-interface growth can remove segments of the original bonding plane as grains from either Cu pad grow into the opposing pad. Chang et al. used a difference in the mean grain sizes of the two pads to promote directional migration. In their Hillert-type description, the speed of the interface is proportional to the difference between the inverse mean grain sizes on the two sides:

$$v = M \cdot \frac{\Delta G}{V_m} = M \cdot 2\gamma \cdot (\frac{1}{r_1} - \frac{1}{r_2}) \tag{1}$$

Equation (1) adapts Hillert’s mean-field description [2] to the net migration of the bonding interface. Further developments for the case of non-planar initial interface are described in [3].

### From local junction motion to net interface migration

A difference in mean grain-boundary energy density can account for a directional bias, but it does not specify how an initially flat interface starts to move under a local curvature law. In the model considered here, a planar segment has zero capillary driving pressure until its shape changes. Residual voids and segregated impurities may also affect the kinetics of the bonded interface.

We take the motion of initially unbalanced triple junctions as the elementary process that generates curvature on the bonding interface.

We distinguish the signed mean displacement of the interface from the total penetration of grains across the initial bonding plane in both directions. The mean displacement can vanish even when grains from both pads cross the plane. We first examine simple junction configurations and then use a statistical approximation to estimate the two quantities in random arrays.

### Governing equations

The initial configuration, for example, of $\perp$-joint (horizontal bonding interface and vertical grain boundary in the “upper” side) is not equilibrium. The resulting force should shift the triple joint “up” (if the pinning by void or oxide is absent), so that the initially planar will be transformed into the curved interface. This curvature becomes the driving force for the movement (protrusion) of this GB interval deeper into upper Cu pad (protrusion of down side 2 into upper side 1).

The triple-junction velocity is proportional to the vector sum of the boundary tensions [4]:

$$\frac{d\mathbf{R}_J}{dt} = M_{TJ}\gamma \sum_{\alpha=1}^{3} \mathbf{t}_{\alpha,J} \tag{2}$$

The local normal velocity of a grain boundary is proportional to its signed curvature:

$$v_n = M_{GB}\gamma\kappa \tag{3}$$

Here $\kappa$ is a local curvature, which in 2D-case is just an inverse curvature radius.

In the limit of slow junction motion, the boundaries can remain nearly straight as they adjust to the moving junctions. In the opposite limit, the junction angles remain close to force balance while boundary migration controls the evolution.

For a boundary represented by a graph $Y(x,t)$, Eq. (3) becomes

$$\frac{\partial Y}{\partial t} = M_{\mathrm{GB}}\gamma \frac{\frac{\partial^2 Y}{\partial x^2}}{1+\left(\frac{\partial Y}{\partial x}\right)^2} \tag{4}$$

If one chooses the width of grain boundary $\delta$ as a characteristic length and $\tau = \frac{\delta^2}{M_{\mathrm{GB}}\gamma}$ as a characteristic time, then eqs (2,3,4) are converted into nondimensional form

$$\frac{drr_{\mathrm{TJ}}}{dtt} = m_{\mathrm{TJ}} \cdot \sum_{\alpha=1}^{3} t_{\alpha} \tag{2nondim}$$

$$\upsilon\upsilon_n = m_{\mathrm{GB}} \cdot \frac{1}{\rho} \tag{3nondim}$$

$$\frac{\partial yy}{\partial tt} = m_{\mathrm{GB}} \frac{\frac{\partial^2 yy}{\partial xx^2}}{1+\left(\frac{\partial yy}{\partial xx}\right)^2} \tag{4nondim}$$

$$m_{\mathrm{GB}} = \frac{M_{\mathrm{GB}} \cdot \gamma \cdot \tau}{\delta^2} = 1, \qquad m_{\mathrm{TJ}} = \frac{M_{\mathrm{TJ}} \cdot \delta}{M_{\mathrm{GB}}} \tag{5}$$

We developed both an analytical scheme (where it was possible), and also a front-tracking numeric model. Main principles can be found in [5, 6].

Most of our simulations are made for the case $m_{\mathrm{TJ}} = \frac{M_{\mathrm{TJ}} \cdot \delta}{M_{\mathrm{GB}}} = 10$.

We also checked that in the case $m_{\mathrm{TJ}} = \frac{M_{\mathrm{TJ}} \cdot \delta}{M_{\mathrm{GB}}} = 0.1$ the GBs become almost straight and evolution is controlled by the TJ movement.

Now we will, step by step, describe elementary models of cross-interface grain growth which start from initially planar bonding interface.

## 2. An isolated triple junction on an initially planar interface (Fig. 1)

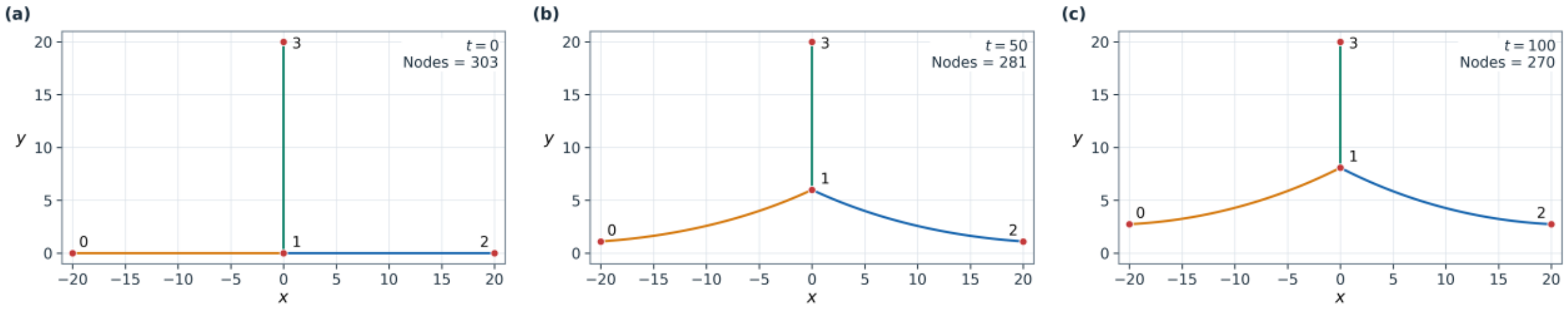

**Fig. 1.** Evolution of an isolated triple junction for equal interface and grain-boundary energies. The lower grain grows into the upper pad with a wedge-shaped profile.

The numerical solution of the dimensionless equations shows upward penetration of the lower grain. Over the interval before the outer endpoints appreciably affect the solution, the junction displacement is approximately proportional to the square root of time (Fig. 2).

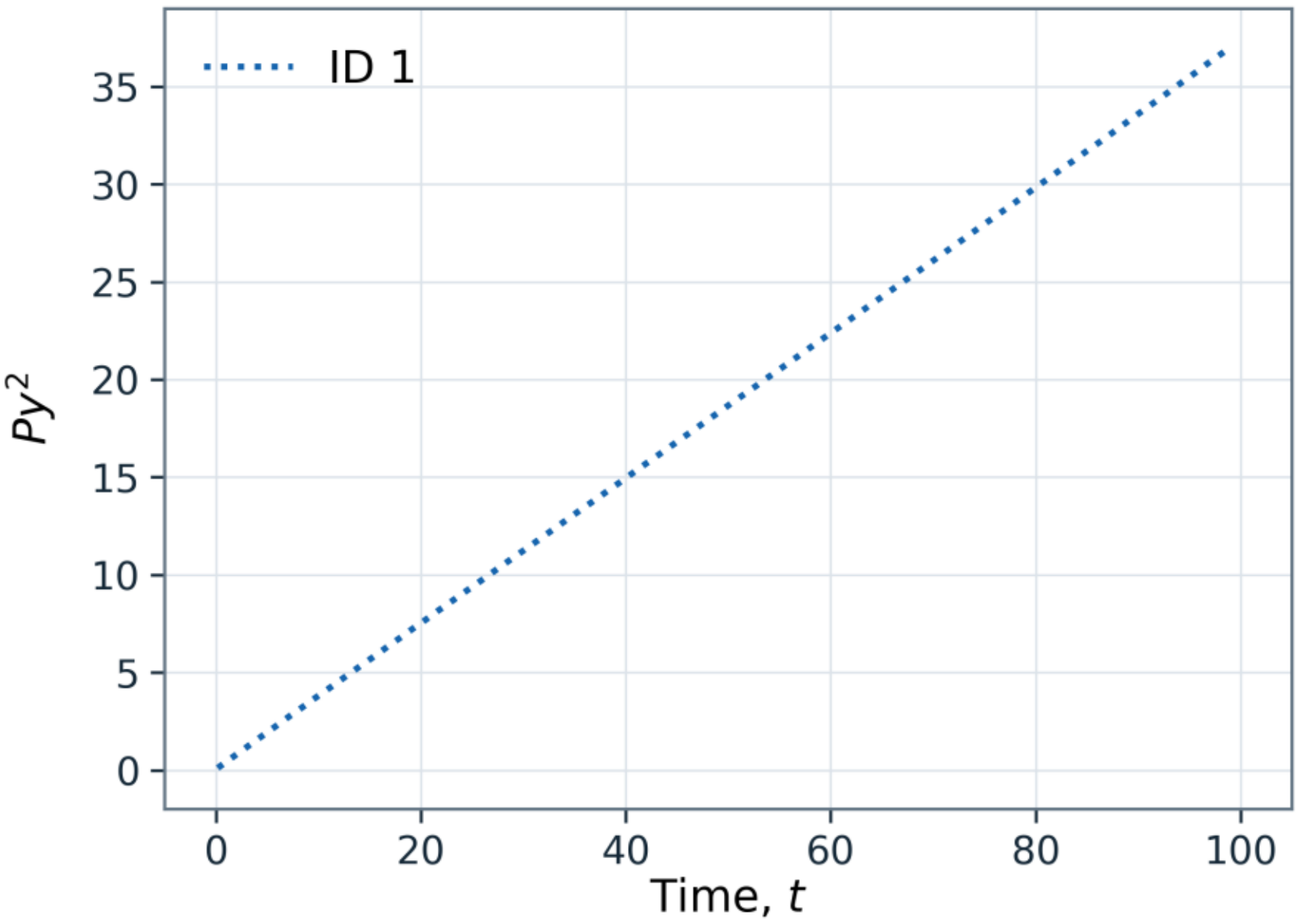

**Fig. 2.** Squared displacement of triple joint versus time at relatively high junction mobility $m_{\mathrm{TJ}} = \frac{M_{\mathrm{TJ}}\delta}{M_{\mathrm{GB}}} = 10$ and relatively low GB-mobility, $m_{\mathrm{GB}} = 1$ (GB-controlled process).

The numerical result motivates the following similarity ansatz for the boundary-controlled limit:

$$Y(t,x) = \sqrt{M_{\mathrm{GB}}\gamma t} \cdot f(\eta = x/\sqrt{M_{\mathrm{GB}}\gamma t}) \tag{6}$$

Substitution into Eq. (4) gives

$$f - \eta\frac{df}{d\eta} = 2\frac{d^2 f/d\eta^2}{1+(df/d\eta)^2} \tag{7}$$

The right branch satisfies the following boundary conditions. The left branch follows by reflection:

$$f'(x=0) = -\cot(\frac{\pi}{3}) = -1/\sqrt{3}, \qquad f(x \to \infty) \to 0 \tag{8}$$

The slope condition follows from local force balance at the junction when all three boundary energies are equal.

Numerical solution of the boundary-value problem by shooting gives

$$Y(t,x=0) = 0.60751 \cdot \sqrt{M_{\mathrm{GB}}\gamma t} \tag{9}$$

so that in nondimensional form

$$[yy(t, x = 0)]^2 = 0.60751^2 \cdot \tau \approx 0.37\tau.$$

The predicted coefficient is close to the slope in Fig. 4.

The preceding calculation assumes that the initial bonding interface and the vertical grain boundary have equal energies and mobilities. The bonding interface may retain nanovoids or segregated impurities after bonding. We therefore also consider unequal boundary energies and mobilities.

Due to the symmetry of this problem, the vertical GB does not move and is gradually “consumed”. For analysis of such problem we still use the same substitution for Y(t,x), only with replacement of $M_{\mathrm{GB}}$with$M_{\mathrm{bond}}and\gamma_{\mathrm{GB}}with\gamma_{\mathrm{bond}}$ (since GB here does not move):

$$Y(t, x) = \sqrt{M_{\mathrm{bond}}\gamma_{\mathrm{bond}}t} \cdot f(\eta = x/\sqrt{M_{\mathrm{bond}}\gamma_{\mathrm{bond}}t}) \tag{10}$$

The boundary conditions become

$$f^{'}(x = 0) = -\frac{(\frac{\gamma_{\mathrm{GB}}}{2\gamma_{\mathrm{bond}}})}{\sqrt{1-(\frac{\gamma_{\mathrm{GB}}}{2\gamma_{\mathrm{bond}}})^2}}, \qquad f(x \to \infty) \to 0 \tag{11}$$

The shooting calculation gives the following similarity law:

$$Y(0, t) = k(r)\sqrt{M_{\mathrm{bond}}\gamma_{\mathrm{bond}}t}, \qquad r = \frac{\gamma_{\mathrm{GB}}}{2\gamma_{\mathrm{bond}}}.$$

For example, $k(0.5) = 0.60751$ and $k(0.2) \approx 0.228$.

**Table 1.** Numerical and approximate similarity coefficients for the isolated triple junction.

| $r = \gamma_{\mathrm{GB}}/(2\gamma_{\mathrm{bond}})$ | $\arcsin(r)$ | $Y^{'}(0)$ | $Y(0)$ | $Y(0)$ – linear approximation |
| --- | --- | --- | --- | --- |
| 0 | 0 | 0 | 0 | 0 |
| 0.1 | 5.74° | -0.1005 | 0.1131 | 0.1128 |
| 0.2 | 11.54° | -0.2041 | 0.2281 | 0.2256 |
| 0.3 | 17.46° | -0.3145 | 0.3469 | 0.3385 |
| 0.4 | 23.58° | -0.4364 | 0.4724 | 0.4514 |
| 0.5 | 30° | -0.5774 | 0.6075 | 0.5642 |

### Analytical approximation

$$Y(0) = \frac{2}{\sqrt{\pi}}r + 0.297 \cdot r^3. \tag{12}$$

The numerical solution provides a reference for assessing the accuracy of the analytical approximation.

## 3. A pair of oppositely oriented triple junctions

We next consider two oppositely oriented triple junctions, referred to here as a triple-junction dipole (Fig. 3).

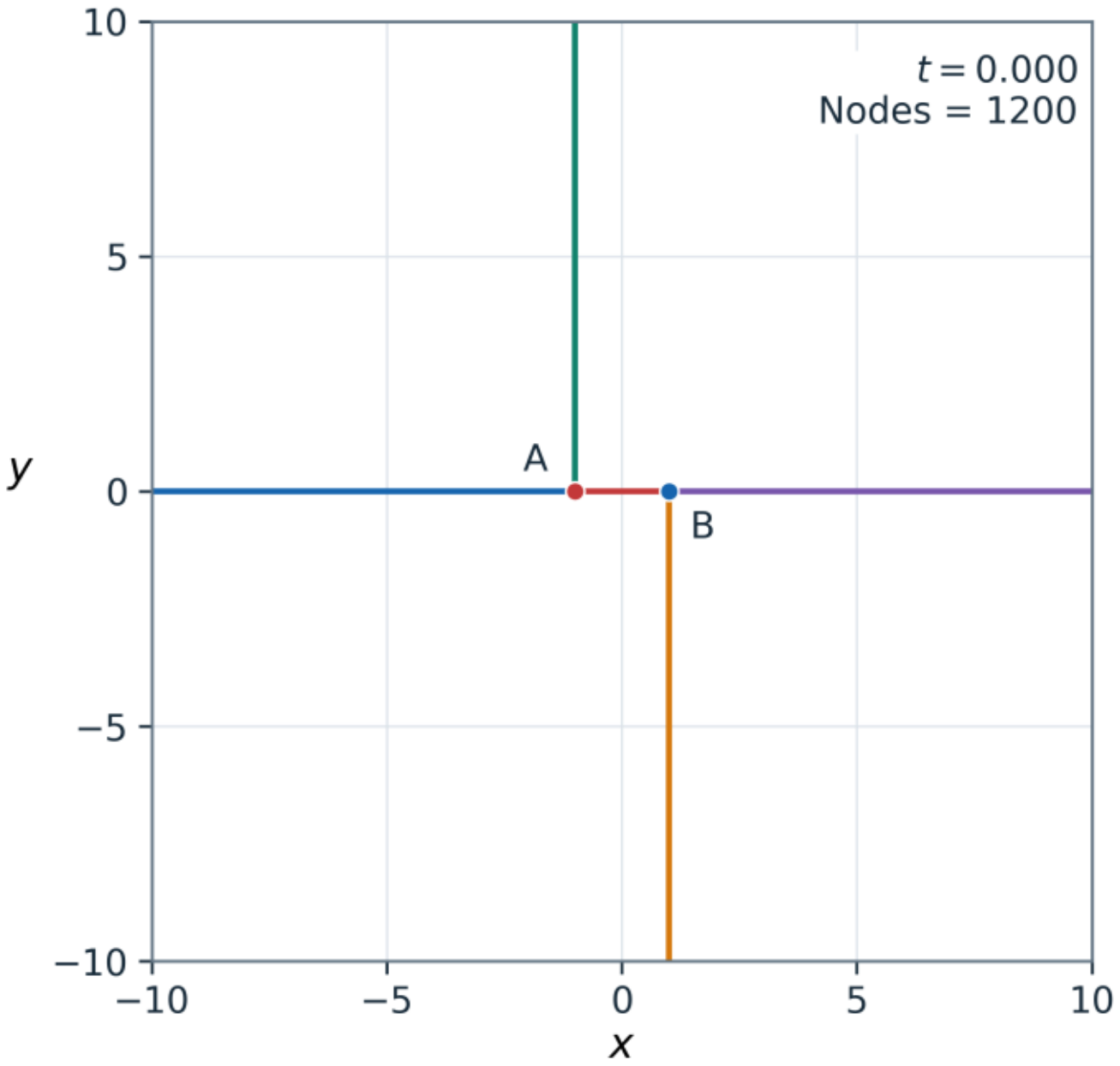

**Fig. 3.** Initial configuration of a triple-junction dipole.

We simulate this configuration with a front-tracking vertex–curve model that assigns separate phenomenological mobilities to the junctions and the boundaries.

The simulations show that the distance between the junctions approaches a square-root dependence on time.

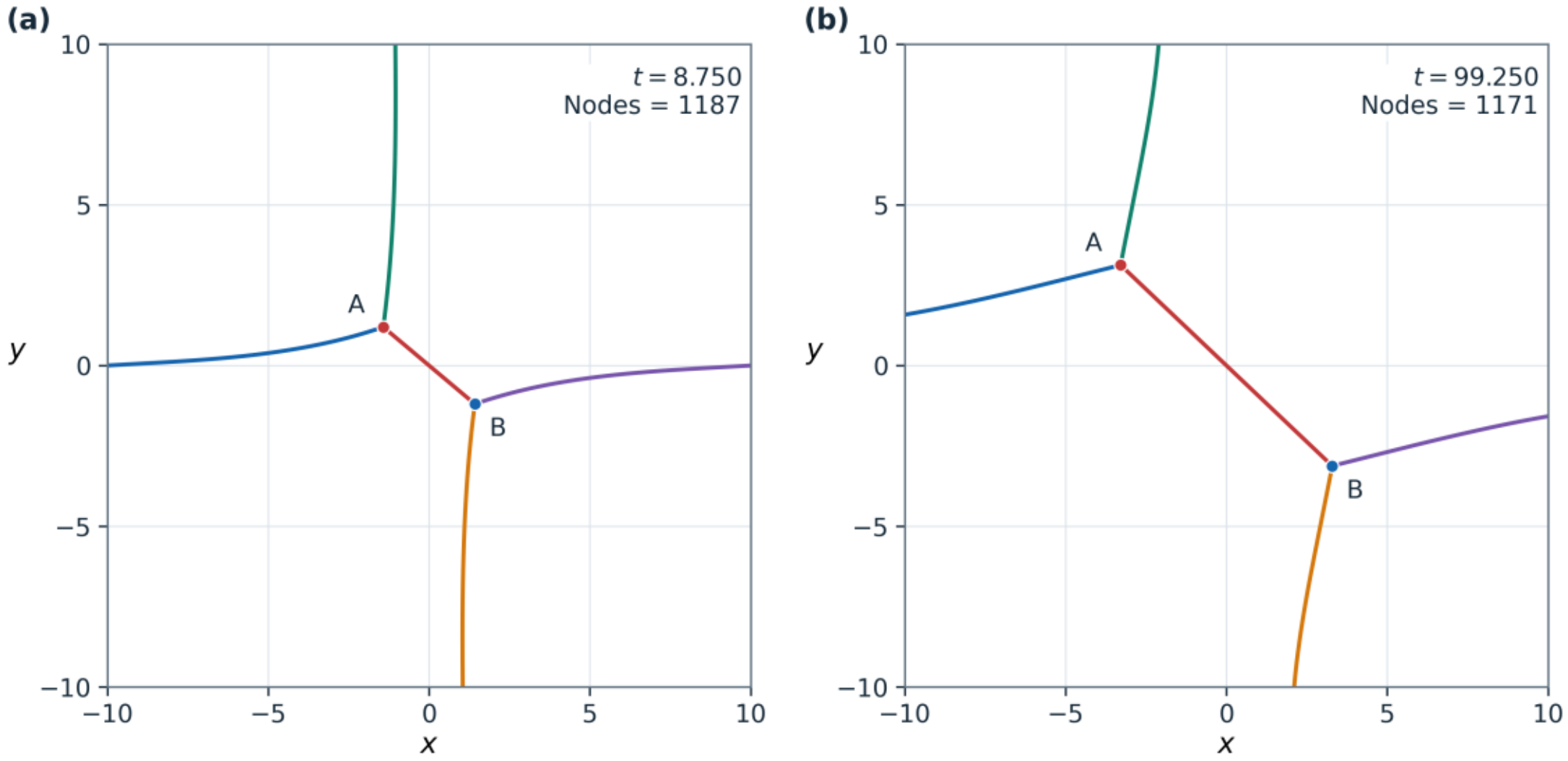

**Fig. 4.** Evolution of a triple-junction dipole.

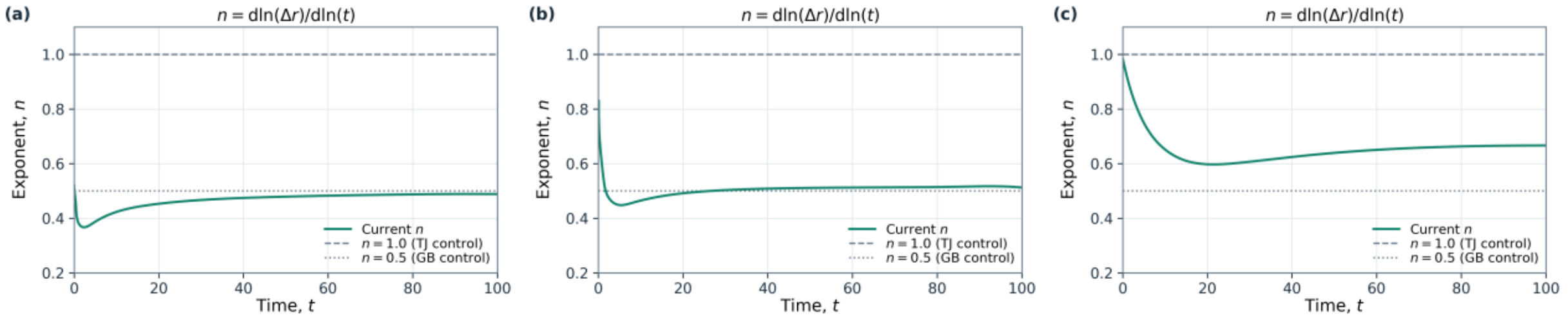

**Fig. 6.** Time dependence of the apparent exponent for the separation between the two junctions at (a) high, (b) intermediate, and (c) low triple-junction mobility.

By central symmetry, the signed mean displacement vanishes. The two grains nevertheless penetrate the opposite pads as the segment between the junctions rotates and lengthens. The junction separation grows approximately as the square root of time in the late regime.

## Self-similar separation of a triple-junction dipole – analytic description

Consider two nearby triple junctions formed where grain boundaries on opposite sides of a Cu–Cu bonding interface meet the interface. We assume isotropic boundary energies, curvature-driven migration, and sufficiently high triple-junction mobility for local force balance to hold throughout the motion. The geometry is centrally symmetric, so the two junctions are located at $(X_J, Y_J)$ and $(-X_J, -Y_J)$. We take the original bonding interface to be $Y = 0$ and consider the junction in the first quadrant. The outer interface branch approaches $Y = 0$ as $X \to \infty$, while the outer grain-boundary branch approaches $X = 0$ as $Y \to \infty$.

We seek a self-similar solution in which

$$X_J(t) = k_x\sqrt{t}, \qquad Y_J(t) = k_y\sqrt{t}. \tag{13}$$

The interface segment joining the two junctions is taken to be straight. In the similarity solution, its inclination $\Psi = \arctan(k_y/k_x)$ is constant. The segment therefore extends along a fixed line through the origin, with zero curvature and zero normal velocity, consistently with curvature-driven migration.

Let $\Gamma_{\text{bond}}$ and $\Gamma_{\text{gb}}$ be the energies per unit area of the interface and the grain boundary, respectively. Let $\phi_x$ be the angle the outgoing interface tangent makes below the positive $X$-axis, and let $\phi_y$ be the angle the outgoing grain-boundary tangent makes to the left of the positive $Y$-axis. The three outward unit tangents at the junction are then

$$(-\cos\Psi, -\sin\Psi), \qquad (\cos\phi_x, -\sin\phi_x), \qquad (-\sin\phi_y, \cos\phi_y).$$

Local force balance requires

$$\begin{gathered} \gamma_{\text{gb}}\cos\phi_y = \gamma_{\text{bond}}(\sin\Psi + \sin\phi_x), \\ \gamma_{\text{gb}}\sin\phi_y + \gamma_{\text{bond}}\cos\Psi = \gamma_{\text{bond}}\cos\phi_x. \end{gathered} \tag{14}$$

On the branch with the outward tangent directions defined above, these equations give

$$\phi_x = \delta - \Psi, \qquad \phi_y = \Psi - \frac{\delta}{2}, \qquad \delta = 2\arcsin(\frac{\gamma_{\text{gb}}}{2\gamma_{\text{bond}}}). \tag{15}$$

The tension triangle thus fixes the relative angles between the three branches. The orientation $\Psi$ of the dipole is selected by the coupled migration of the two outer branches.

Define $D_{\text{bond}} = M_{\text{bond}}\gamma_{\text{bond}}$ and $D_{\text{gb}} = M_{\text{gb}}\gamma_{\text{gb}}$, where $M_{\text{bond}}$ and $M_{\text{gb}}$ are the respective mobilities. In graph coordinates, the curvature-driven migration equations are

$$\begin{gathered} \frac{\partial Y_{\text{bond}}}{\partial t} = D_{\text{bond}} \frac{\partial^2 Y_{\text{bond}}/\partial X^2}{1+(\partial Y_{\text{bond}}/\partial X)^2}, \\ \frac{\partial X_{\text{gb}}}{\partial t} = D_{\text{gb}} \frac{\partial^2 X_{\text{gb}}/\partial Y^2}{1+(\partial X_{\text{gb}}/\partial Y)^2}. \end{gathered} \tag{16}$$

We write the outer profiles in junction-centered similarity coordinates as

$$\begin{gathered} Y_{\text{bond}}(X,t) = \sqrt{D_{\text{bond}}t}\, f_{\text{bond}}(\eta), \qquad \eta = \frac{X-X_J(t)}{\sqrt{D_{\text{bond}}t}}, \\ X_{\text{gb}}(Y,t) = \sqrt{D_{\text{gb}}t}\, f_{\text{gb}}(\xi), \qquad \xi = \frac{Y-Y_J(t)}{\sqrt{D_{\text{gb}}t}}. \end{gathered} \tag{17}$$

Since the time derivatives in Eq. (16) are taken at fixed laboratory coordinates, the motion of the junction enters the similarity equations through $t\ \partial_t \eta = -(\eta + k_x/\sqrt{D_{\text{bond}}})/2$ and $t\ \partial_t \xi = -(\xi + k_y/\sqrt{D_{\text{gb}}})/2$. The resulting equations are

$$
\begin{gathered}
\frac{f_{\text{bond}}''}{1+(f_{\text{bond}}')^2} = \frac{1}{2}\left[f_{\text{bond}} - \left(\eta + \frac{k_x}{\sqrt{D_{\text{bond}}}}\right)f_{\text{bond}}'\right], \qquad \eta > 0, \\
\frac{f_{\text{gb}}''}{1+(f_{\text{gb}}')^2} = \frac{1}{2}\left[f_{\text{gb}} - \left(\xi + \frac{k_y}{\sqrt{D_{\text{gb}}}}\right)f_{\text{gb}}'\right], \qquad \xi > 0.
\end{gathered}
\tag{18}
$$

Each prime denotes differentiation with respect to the corresponding similarity coordinate. The far-field and junction conditions are

$$
\begin{gathered}
f_{\text{bond}}(\infty) = 0, f_{\text{gb}}(\infty) = 0, \\
f_{\text{bond}}'(0) = -\tan\phi_x, f_{\text{gb}}'(0) = -\tan\phi_y, \\
\sqrt{D_{\text{bond}}}f_{\text{bond}}(0) = k_y, \sqrt{D_{\text{gb}}}f_{\text{gb}}(0) = k_x,
\end{gathered}
\qquad k_y = k_x \tan\Psi.
\tag{19}
$$

Equations (15), (18), and (19) form a coupled boundary-value problem for the two profiles and the junction trajectory.

Table 2 reports the results for equal mobilities. Far-field cutoffs of 8 and 12 give the same values to the precision shown.

**Table 2.** Dimensionless junction coordinates, dipole inclination, and full triple-junction separation for $M_{\text{bond}} = M_{\text{gb}}$.

| $\Gamma_{\text{bond}}/\Gamma_{\text{gb}}$ | $f_{\text{bond}}(0)$ | $f_{\text{gb}}(0)$ | $\Psi$ | $L_{\text{TJ}}/\sqrt{D_{\text{bond}}t}$ |
| --- | --- | --- | --- | --- |
| 1.0 | 0.272522 | 0.272522 | 45.0000° | 0.770810 |
| 1.5 | 0.124012 | 0.240755 | 32.2464° | 0.464848 |
| 2.0 | 0.069087 | 0.206875 | 25.2805° | 0.323553 |

The full distance between the junctions is

$$
L_{\text{TJ}}(t) = 2\sqrt{X_J^2 + Y_J^2} = 2\sqrt{D_{\text{gb}}f_{\text{gb}}(0)^2 + D_{\text{bond}}f_{\text{bond}}(0)^2}\sqrt{t}.
\tag{20}
$$

For equal energies and mobilities, the dipole separates along the $45^\circ$ direction and the two outer profiles are related by interchange of the coordinate axes. Increasing $\Gamma_{\text{bond}}/\Gamma_{\text{gb}}$ rotates the separation direction toward the original interface and decreases the separation prefactor in units of $\sqrt{D_{\text{bond}}}$. For a dipole with finite initial spacing, Eq. (20) provides a late-time prediction that can be tested by comparing both the slope of $L_{\text{TJ}}^2(t)$ and the limiting inclination $\Psi$ with the numerical evolution.

Note that the existence of self-similar expanding solutions of the curvature flow on planar networks was analyzed in [7].

# 4. A periodic array of junctions on one side of the bonding interface

## 4.1. Vertical GBs

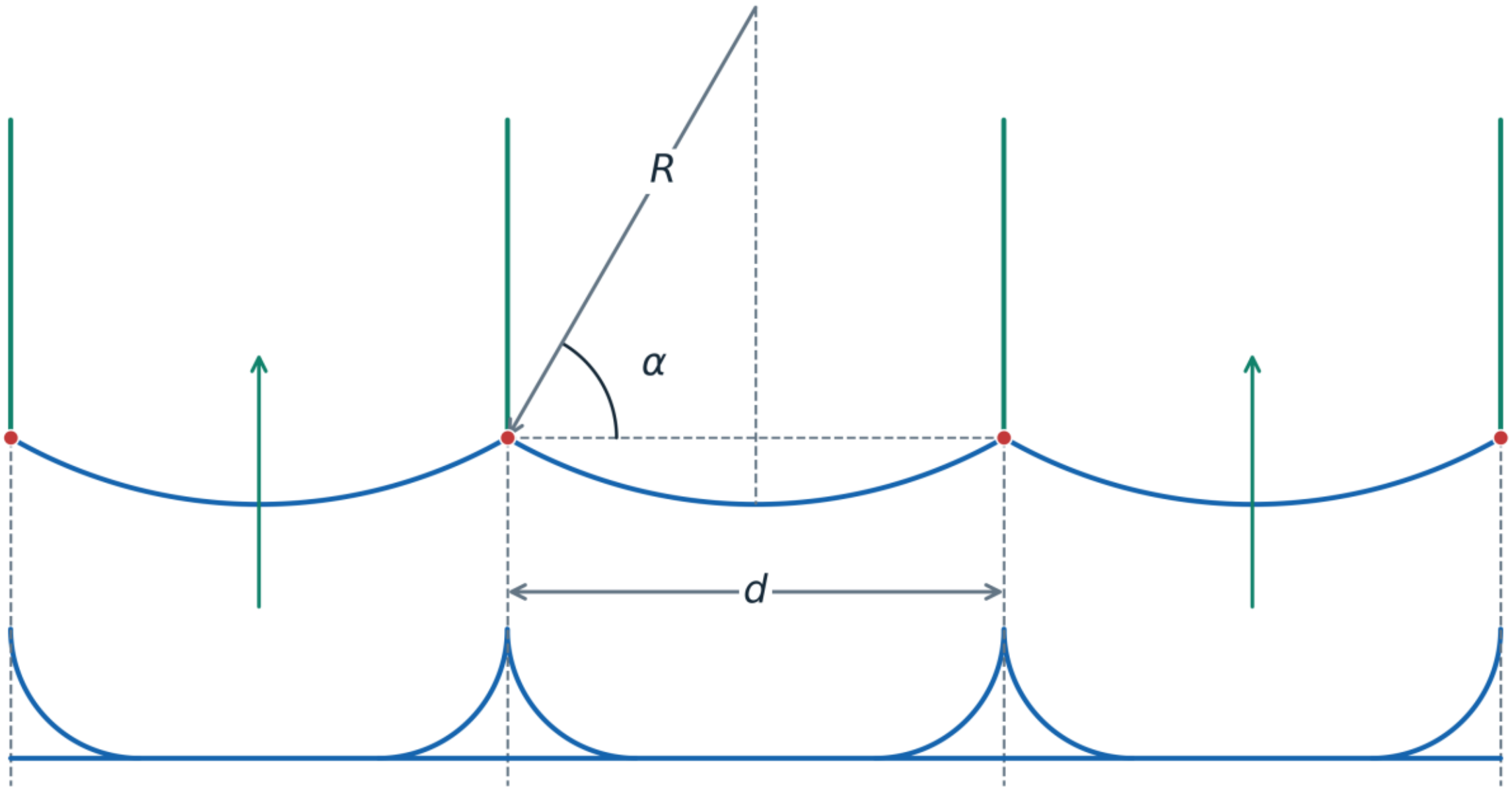

**Fig. 7.** Evolution of a periodic array of upper grains in contact with a single lower grain.

Mechanical equilibrium at each TJ implies (at Fig. 8) $\cos\alpha = \gamma_{\mathrm{GB}}/2\gamma_{\mathrm{bond}}$

As mentioned above, the initial configuration of ⊥-joints is not equilibrium. The resulting force shifts the triple joint up, so that the initially planar will be transformed into the curved interface This curvature becomes the driving force for the movement of this GB interval deeper into upper Cu pad. In stationary symmetric case (if we have a regular array of neighboring up-up joints) these GBs will become the arcs with the curvature radius

$R = \frac{d/2}{\cos\alpha}$, where, in our specific case of equal surface tensions,

$$\alpha = \arccos\gamma_{\mathrm{GB}}/2\gamma_{\mathrm{bond}}.$$

The circular-arc estimate for the propagation speed is

$$U_{\mathrm{up}} = M_{\mathrm{GB}}\gamma_{\mathrm{GB}}\frac{2\cos\alpha}{d} = M_{\mathrm{GB}}\frac{(\gamma_{\mathrm{GB}})^2}{d\cdot\gamma_{\mathrm{bond}}} \tag{21}$$

The relevant mobility is that of the migrating bonding interface.

For fixed junction angles, the estimate gives an inverse-spacing dependence, consistent with the functional form of a Hillert-type law in the limit of a much larger grain on the opposite side.

## 4.2. Influence of boundary inclination

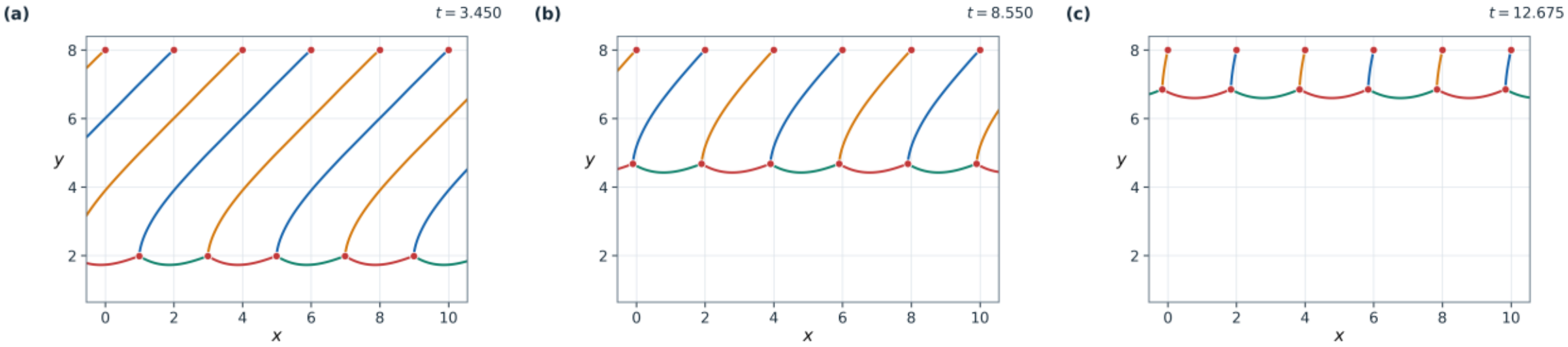

**Fig. 8.** Evolution of a periodic array of junctions with initially inclined boundaries. All panels use the same spatial scale. The simulated cell is repeated horizontally to show the continuity of the interface across periodic boundaries.

Consider parallel boundaries in the upper pad inclined at an angle $\beta$ to the bonding plane. Let $d$ be their normal spacing.

$d_x = d/\sin\beta$. As one can see from Fig. 8, the inclined grain boundaries become curved, to provide the locally equilibrium angles. Velocity of interface movement is

$$U_{\text{up}} = M_{\text{GB}}\gamma_{\text{GB}}\frac{2\cos\alpha}{d}\sin\beta \tag{22}$$

## 5. A periodic array of alternating triple junctions

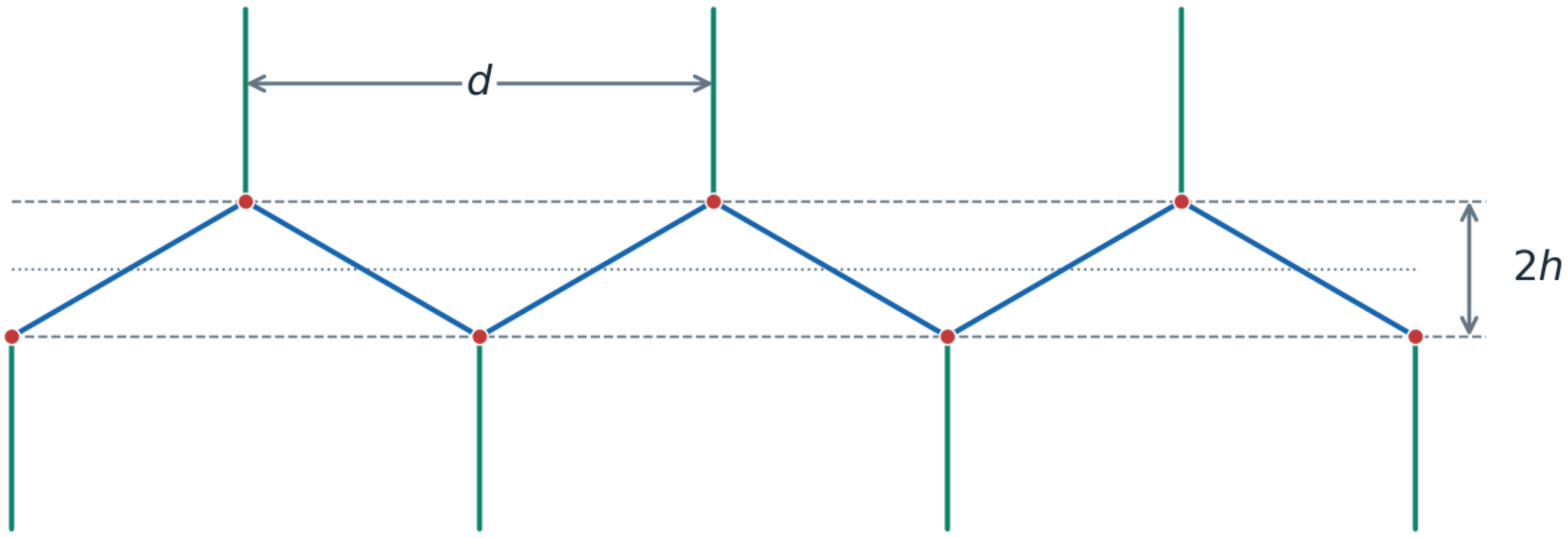

**Fig. 9.** Equilibrium geometry of a periodic array of alternating junctions.

The junctions initially move in opposite directions and slow as the interface approaches a stationary zigzag. The predicted peak-to-peak height is

For the geometry in Fig. 10, equal boundary energies give

$$2h = (d/2)\cot\alpha = \frac{d}{2\sqrt{3}}. \tag{23}$$

The mean vertical velocity is zero.

## 6. A pair of equally oriented triple junctions

We now consider two nearby junctions on the same side of the interface. In the simulation, the junctions approach one another until a topological rearrangement occurs.

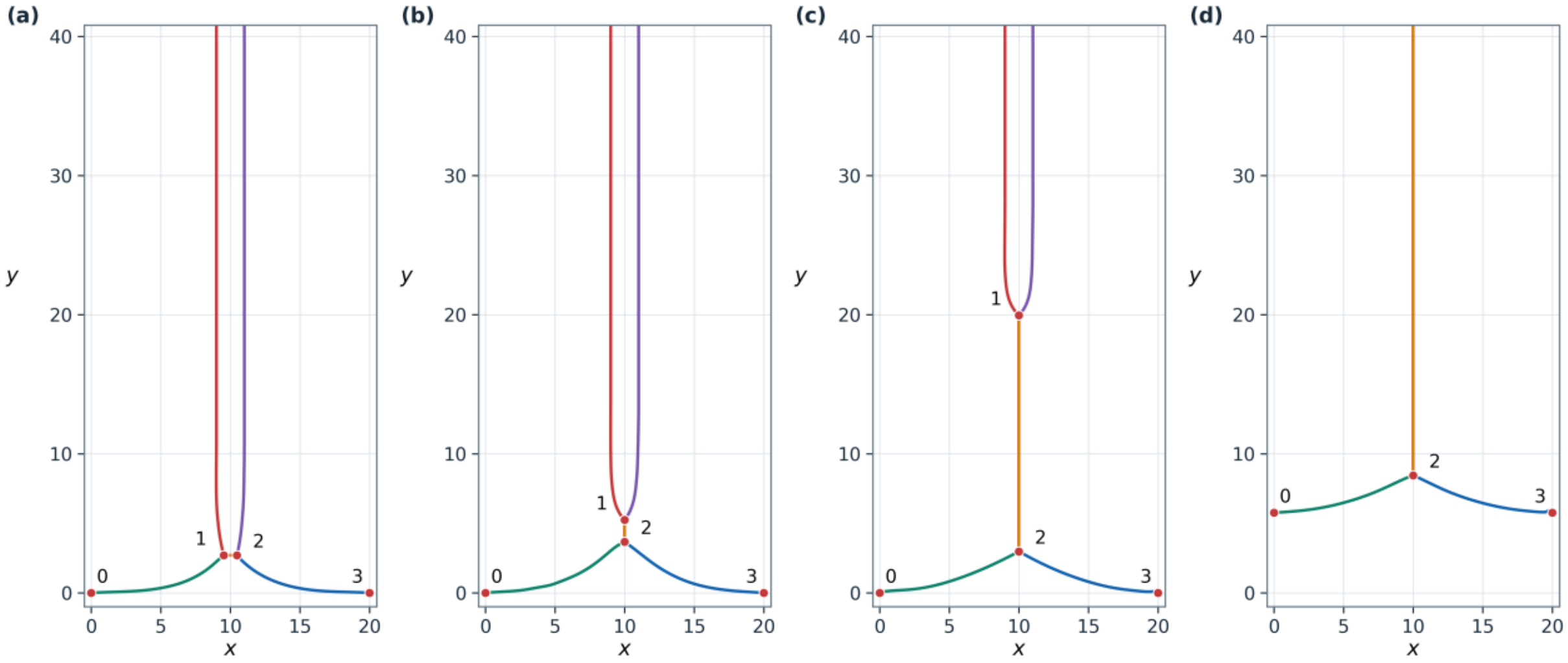

**Fig. 10.** Topological rearrangement of two nearby junctions with the same orientation.

After the topological rearrangement in Fig. 11, the two initially side-by-side triple junctions lie on the same vertical line. The upper junction (1) and the lower junction (2) are connected by a newly formed grain boundary. We consider the boundary-controlled limit, in which the triple junctions remain close to local capillary equilibrium.

For the lower junction, we use the isolated-junction result of Section 4. In the time interval before the finite lateral extent of the bonding interface affects the motion, its displacement is approximated by

$$Y_2(t) - Y_2(0) \simeq k(r)\sqrt{D_{\text{bond}}t}, \qquad r = \frac{\gamma_{\text{GB}}}{2\gamma_{\text{bond}}}, \qquad D_{\text{bond}} = M_{\text{bond}}\gamma_{\text{bond}}.$$

Here time is measured from the rearrangement, and the approximation assumes that the initial profile of the outer branches can be treated as flat on the scale of their subsequent motion. For example, $k(0.5) = 0.60751$ and $k(0.2) \approx 0.228$.

For the upper junction, assume that the two pre-existing grain boundaries and the newly formed boundary have the same energy $\gamma_{\text{GB}}$, so that all three junction angles are $120^\circ$. The new boundary lies at $X = 0$, and the outer branches approach $X = \pm d/2$ far above the junction. Here $d$ is the full spacing between the two pre-existing grain boundaries. On the right branch, $X$ increases from zero at $Y = Y_1(t)$ to $d/2$ as $Y \to \infty$. Its curvature-driven motion obeys

$$\frac{\partial X}{\partial t} = D_{\text{GB}} \frac{\partial^2 X / \partial Y^2}{1 + (\partial X / \partial Y)^2}, \qquad D_{\text{GB}} = M_{\text{GB}}\gamma_{\text{GB}}.$$

We seek a steadily translating profile and define $\xi = 2X/d$, $\eta = 2[Y - Y_1(t)]/d$, and $V_1 = \dot{Y}_1$. With primes denoting derivatives with respect to $\eta$, the equation becomes

$$-V_1 \xi' = \frac{2D_{\text{GB}}}{d} \frac{\xi''}{1 + (\xi')^2}.$$

The right branch leaves the junction at $30^\circ$ above the horizontal, so $\xi'(0) = cot 30^\circ = \sqrt{3}$. Its far-field conditions are $\xi(\infty) = 1$ and $\xi'(\infty) = 0$, while $\xi(0) = 0$. Setting $f = (\xi')^2$ gives

$$f' = -\frac{V_1 d}{D_{\text{GB}}} f(1 + f), \qquad f(0) = 3,$$

and hence

$$f(\eta) = \frac{1}{(4/3)\exp(V_1 d\eta/D_{\text{GB}}) - 1}.$$

Since $\xi' > 0$, the prescribed spacing gives

$$1 = \int_0^\infty \sqrt{f(\eta)}\, d\eta = \frac{D_{\text{GB}}}{V_1 d} \int_0^\infty \frac{dz}{\sqrt{(4/3)e^z - 1}}.$$

With $u = \sqrt{(4/3)e^z - 1}$, the dimensionless integral is $2\int_{1/\sqrt{3}}^\infty (1 + u^2)^{-1}\, du = 2\pi/3$. Thus the upper junction translates at the speed

$$V_1 = \frac{2\pi}{3} \frac{D_{\text{GB}}}{d}.$$

If both approximations hold on a common time interval starting at $t_r > 0$, the length $h = Y_1 - Y_2$ of the connecting boundary evolves as

$$h(t) \simeq h(t_r) + V_1(t - t_r) - k(r)\sqrt{D_{\text{bond}}}(\sqrt{t} - \sqrt{t_r}).$$

Within that interval, the connecting boundary lengthens once $V_1 > k(r)\sqrt{D_{\text{bond}}}/(2\sqrt{t})$. The reverse inequality predicts shortening only at times when both approximations apply and the connecting boundary still exists. The translating solution does not determine the instantaneous velocity at the rearrangement.

## 7. A mean-field approximation for random arrays of triple junctions

### Boundaries perpendicular to the bonding interface

Imagine the initial interface of length $L$ between “up” and “down” Cu pads. Initial mean grain size of the “up” pad is $d_1 = d_{\text{up}}$, initial mean size of the “down” pad is $d_2 = d_{\text{down}}$. Then we have $N_1 = N_{\text{up}} = L/d_1$ TJs of the form $\perp$ and $N_2 = N_{\text{down}} = L/d_2$ TJs of the form “T”. Triple Joint $\perp$ is a joint of two “up”-grains (separated by the vertical grain boundary) and one “down”-grain below interface. Triple joint “T” is a joint of two “down”-grains separated by vertical grain boundary and one “up” grain over interface. Probability for arbitrarily chosen TJ to be “up” is

$$p_{\text{up}} = p_+ = \frac{N_{\text{up}}}{N_{\text{up}}+N_{\text{down}}} = \frac{L/d_{\text{up}}}{L/d_{\text{up}}+L/d_{\text{down}}} = \frac{d_{\text{down}}}{d_{\text{up}}+d_{\text{down}}} \tag{24a}$$

The corresponding probability for a downward-oriented junction is

$$p_{\text{down}} = p_- = \frac{N_{\text{down}}}{N_{\text{up}}+N_{\text{down}}} = \frac{L/d_{\text{down}}}{L/d_{\text{up}}+L/d_{\text{down}}} = \frac{d_{\text{up}}}{d_{\text{up}}+d_{\text{down}}} \tag{24b}$$

Thus, we have three different configurations for the neighboring TJs: “up-up” ($\perp - \perp$), “down-down” ($T - T$) and “up-down” or “down-up” ($\perp - T$).

We assume that the orientations of successive junctions are statistically independent. The resulting probabilities are

$$p_{\text{up}-\text{up}} = p_{\text{up}}p_{\text{up}} = \left(\frac{d_{\text{down}}}{d_{\text{up}}+d_{\text{down}}}\right)^2 \tag{25a}$$

$$p_{\text{down}-\text{down}} = p_{\text{down}}p_{\text{down}} = \left(\frac{d_{\text{up}}}{d_{\text{up}}+d_{\text{down}}}\right)^2 \tag{25b}$$

$$2p_{\text{up}-\text{down}} = 2p_{\text{up}}p_{\text{down}} = \frac{2d_{\text{up}}d_{\text{down}}}{(d_{\text{up}}+d_{\text{down}})^2} \tag{25c}$$

We assign zero mean vertical velocity to mixed-orientation pairs, consistent with the symmetry of the isolated dipole.

If total number of TJs is $N_{\text{total}} = (L/d_{\text{up}} + L/d_{\text{down}})$, then the number of intervals between nearest neighbors is $N_{\text{total}} - 1 \cong N_{\text{total}}$.

We estimate the number of upward–upward intervals as

$$N_{\text{total}}p_{\text{up}-\text{up}} = (L/d_{\text{up}} + L/d_{\text{down}})\left(\frac{d_{\text{down}}}{d_{\text{up}}+d_{\text{down}}}\right)^2 = \frac{L}{d_{\text{up}}+d_{\text{down}}}\frac{d_{\text{down}}}{d_{\text{up}}} \tag{26}$$

and assign to each such interval the characteristic length $d_{\text{up}}$.

Similarly, we estimate the number of downward–downward intervals as

$$N_{\text{total}}p_{\text{down}-\text{down}} = (L/d_{\text{up}} + L/d_{\text{down}})\left(\frac{d_{\text{up}}}{d_{\text{up}}+d_{\text{down}}}\right)^2 = \frac{L}{d_{\text{up}}+d_{\text{down}}}\frac{d_{\text{up}}}{d_{\text{down}}} \tag{27}$$

and assign to each such interval the characteristic length $d_{\text{down}}$

To close the model, we make the following approximations:

1. each pair of “up-up” joints generates up-movement of grain boundary between these joints with velocity $U_{\text{up}} = M_{\text{GB}}\gamma\frac{2\cos\alpha}{d_{\text{up}}}$. (Of course, this is an approximation, because the used equation was derived for periodic array of up-joints)

2. each pair of “down-down” joints generates down-movement of grain boundary between these joints with velocity $U_{\text{down}} = -M_{\text{GB}}\gamma_{\text{GB}}\frac{2\cos\alpha}{d_{\text{down}}}$

3. Mixed-orientation intervals make no contribution to the sustained protrusion rate in this closure.

The increment in area swept by lower grains into the upper pad, equivalently the increment in volume per unit out-of-plane thickness, is

$$
\begin{gathered}
dV(\text{protrusion down} \rightarrow \text{up}) = N_{\text{total}} p_{\text{up}-\text{up}} \cdot U_{\text{up}} \cdot d_{\text{up}} \cdot dt \\
= \frac{L}{d_{\text{up}} + d_{\text{down}}} \frac{d_{\text{down}}}{d_{\text{up}}} \cdot M_{\text{GB}}\gamma_{\text{GB}} \frac{2\cos\alpha}{d_{\text{up}}} \cdot d_{\text{up}} \cdot dt \\
= 2L\cos\alpha M_{\text{GB}}\gamma_{\text{GB}} \cdot \frac{1}{d_{\text{up}} + d_{\text{down}}} \frac{d_{\text{down}}}{d_{\text{up}}} \cdot dt
\end{gathered}
$$

The corresponding increment for upper grains advancing into the lower pad is

$$
dV(\text{protrusion up} \rightarrow \text{down}) = 2L\cos\alpha M_{\text{GB}}\gamma_{\text{GB}} \cdot \frac{1}{d_{\text{up}} + d_{\text{down}}} \frac{d_{\text{up}}}{d_{\text{down}}} \cdot dt
$$

## Mean migration and mutual protrusion

$$
\begin{gathered}
U_{\text{mean}} = \frac{dV(\text{protrusion down} \rightarrow \text{up}) - dV(\text{protrusion up} \rightarrow \text{down})}{L \cdot dt} \\
= 2\cos\alpha M_{\text{GB}}\gamma_{\text{GB}} \cdot \frac{1}{d_{\text{up}} + d_{\text{down}}} \cdot \left(\frac{d_{\text{down}}}{d_{\text{up}}} - \frac{d_{\text{up}}}{d_{\text{down}}}\right) \\
= 2\cos\alpha M_{\text{GB}}\gamma_{\text{GB}} \cdot \left(\frac{1}{d_{\text{up}}} - \frac{1}{d_{\text{down}}}\right)
\end{gathered}
\tag{28}
$$

Equation (28) recovers the inverse-size-difference dependence of the Hillert-type model under the assumptions of this statistical closure.

The sum of the two directed area increments per unit initial interface length gives the mutual protrusion rate:

$$
\begin{gathered}
U_{\text{mutual}} = \frac{dV(\text{protrusion down} \rightarrow \text{up}) + dV(\text{protrusion up} \rightarrow \text{down})}{L \cdot dt} \\
= 2\cos\alpha M_{\text{GB}}\gamma \cdot \frac{1}{d_{\text{up}} + d_{\text{down}}} \cdot \left(\frac{d_{\text{down}}}{d_{\text{up}}} + \frac{d_{\text{up}}}{d_{\text{down}}}\right)
\end{gathered}
\tag{29}
$$

Minimal value of the expression $\left(\frac{d_1}{d_2} + \frac{d_2}{d_1}\right)$ is reached at equal $d_1 = d_2$, therefore, for symmetric case $d_1 = d_2$ we expect the minimal mutual protrusion among all systems with the fixed sum $d_{\text{up}} + d_{\text{down}}$.

Yet, in our experimental example $d_{\text{up}} = 125\,\text{nm}$ is fixed, and $d_{\text{down}} > d_{\text{up}}$ varies. Under such constraint, as one can easily check, the minimum of erasure rate $U_{\text{mutual}}$ is reached for $d_{\text{down}} = (1 + \sqrt{2})d_{\text{up}} = 2.41\,d_{\text{up}} = 300\,\text{nm}$.

## Inclined boundaries

One can easily check that for the case of inclined arrays of GBs from both sides all algebra remains the same both for probabilities, for number of up-up, down-down, up-down intervals, for velocities, with only change $d_{\text{up}} \rightarrow \frac{d_{\text{up}}}{\sin\beta_{\text{up}}}, d_{\text{down}} \rightarrow \frac{d_{\text{down}}}{\sin\beta_{\text{down}}}$. It includes assigning to each moving up-interval the characteristic length $\frac{d_{\text{up}}}{\sin\beta_{\text{up}}}$ and to each moving down-down interval the characteristic length $\frac{d_{\text{down}}}{\sin\beta_{\text{down}}}$.

$$U_{\text{mean}} = 2\cos\alpha M_{\text{GB}}\gamma \cdot \left(\frac{\sin\beta_{\text{up}}}{d_{\text{up}}} - \frac{\sin\beta_{\text{down}}}{d_{\text{down}}}\right) \tag{30}$$

$$U_{\text{mutual}} = 2\cos\alpha M_{\text{GB}}\gamma \cdot \frac{\left(\frac{d_{\text{down}}\ \sin\beta_{\text{up}}}{d_{\text{up}}\ \sin\beta_{\text{down}}} + \frac{d_{\text{up}}\ \sin\beta_{\text{down}}}{d_{\text{down}}\ \sin\beta_{\text{up}}}\right)}{d_{\text{up}}/\sin\beta_{\text{up}} + d_{\text{down}}/\sin\beta_{\text{down}}} \tag{31}$$

## 8. Future work on pinning

Residual voids and oxide particles can impede the motion of triple junctions and grain-boundary segments. The following threshold model introduces separate criteria for junction motion and boundary migration.

Let us denote the sum of GB tension per one triple joint a capillary force $F_{\text{TJ}}^{\text{capillary}} = \sum_{\alpha=1}^{3} t_{\alpha}$

$$\frac{dR_{\text{TJ}}}{dt} = \begin{cases} M_{\text{TJ}} \cdot \left(1 - \frac{F_{\text{TJ}}^{\text{threshold}}}{F_{\text{TJ}}^{\text{capillary}}}\right) F_{\text{TJ}}^{\text{capillary}}, \frac{F_{\text{TJ}}^{\text{threshold}}}{/F_{\text{TJ}}^{\text{capillary}}/} < 1 \\ 0, \frac{F^{\text{threshold}}}{/F_{\text{TJ}}^{\text{capillary}}/} > 1 \end{cases} \tag{32}$$

The local capillary pressure is

$$P^{\text{capillary}} = \gamma\kappa = \gamma \cdot \frac{1}{\rho}$$

The boundary normal velocity in this threshold model is

$$V_n = \begin{cases} M_{\text{GB}} \cdot (P^{\text{capillary}} - P_{\text{GB}}^{\text{threshold}}), P^{\text{capillary}} > P_{\text{GB}}^{\text{threshold}} \\ 0, P^{\text{capillary}} < P_{\text{GB}}^{\text{threshold}} \end{cases} \tag{33}$$

## 9. Conclusions

An isolated triple junction and a centrally symmetric dipole exhibit square-root kinetics in the boundary-controlled limit. For equal boundary energies and mobilities, the dipole axis makes an angle of 45° with the original bonding plane and the full separation is approximately 0.770810 times the square root of the common reduced mobility times time. At equal mobilities, the calculations show that increasing the ratio of bonding-interface energy to grain-boundary energy decreases both the inclination and the separation prefactor when scaled with the bonding-interface reduced mobility. The dipole produces cross-plane penetration in both directions while its signed mean displacement vanishes by symmetry.

A statistical closure based on local junction configurations recovers a Hillert-type dependence for the net interface velocity:

$$U_{\text{mean}} = 2\cos\alpha M_{\text{GB}}\gamma \cdot \left(\frac{1}{d_{\text{up}}} - \frac{1}{d_{\text{down}}}\right)$$

At fixed upper-pad grain size, the predicted signed velocity increases with lower-pad grain size.

The model gives the following rate for mutual penetration across the initial plane:

$$U_{\text{mutual}} = 2\cos\alpha M_{\text{GB}}\gamma \cdot \frac{1}{d_{\text{up}} + d_{\text{down}}} \cdot \left(\frac{d_{\text{down}}}{d_{\text{up}}} + \frac{d_{\text{up}}}{d_{\text{down}}}\right).$$

The signed mean displacement quantifies directional bias. The total area occupied by grains that penetrate the opposing pads quantifies mutual penetration and can increase even when the net displacement vanishes. The fraction of the original bonding plane crossed by continuous grains is a separate measure of interface elimination.